\documentclass[journal=apchd5,manuscript=article]{achemso}

\usepackage[version=3]{mhchem}
\usepackage{amsmath}
\usepackage{xcolor}
\usepackage[T1]{fontenc}
\usepackage{textcomp}
\usepackage{bm}

\title{Chiral sensing of nanoscale analytes along dielectric waveguides}

\author{Alice De Corte}
\affiliation{Micro- and Nanophotonic Materials Group, Research Institute for Materials Science and Engineering, University of Mons, 20 Place du Parc, 7000 Mons, Belgium}
\email{alice.decorte@umons.ac.be}

\author{Tom T. C. Sistermans}
\affiliation{Photonics Research Group, Ghent University-imec, 9052 Ghent, Belgium}
\alsoaffiliation{Center for Nano- and Biophotonics, Ghent University, 9052 Ghent, Belgium}

\author{Ankit K. Singh}
\affiliation{Photonics Research Group, Ghent University-imec, 9052 Ghent, Belgium}
\alsoaffiliation{Center for Nano- and Biophotonics, Ghent University, 9052 Ghent, Belgium}

\author{Alberto G. Curto}
\affiliation{Photonics Research Group, Ghent University-imec, 9052 Ghent, Belgium}
\alsoaffiliation{Center for Nano- and Biophotonics, Ghent University, 9052 Ghent, Belgium}
\email{alberto.curto@ugent.be}

\author{Bjorn Maes}
\affiliation{Micro- and Nanophotonic Materials Group, Research Institute for Materials Science and Engineering, University of Mons, 20 Place du Parc, 7000 Mons, Belgium}


\begin{document}

\maketitle

\begin{abstract}
 
Detecting minute volumes of chiral molecules is a pressing challenge in biomedicine. Conventional free-space techniques, such as circular dichroism, suffer from limited sensitivity due to single-pass interaction with the sample. 
Waveguiding can extend optical path length by allowing light to travel through a molecular layer over longer distances, with further amplification achievable by integrating resonators.
Here, we quantify both circular dichroism and optical rotation in dielectric waveguides induced by nanoscale chiral analytes as the splitting between the complex effective index of circularly polarized guided modes.
Using a mode solver, we compare two configurations of cylindrical dielectric waveguides: a chiral shell, where the analyte uniformly coats the waveguide, and a chiral core, where the analyte is confined to its center.
By calculating the chirality-induced effective index splitting, we find that the chiroptical response is maximized for waveguides with a high index and small radius.
We explore the role of complex chirality (Pasteur) parameters and identify chirality transfer as cross‑coupling terms in the effective index.
Chiral coupled-mode theory reproduces the simulation results, elucidating the underlying mechanisms.
Finally, we validate our 2D mode-solver approach against full 3D simulations for propagation over finite distances.
Our findings provide the foundation for understanding molecule-induced chiroptical effects with guided waves and for realizing more complex photonic integrated circuits for on-chip chiral sensing.

\end{abstract}

\section{Introduction}

Identifying molecular chirality is crucial in chemistry and biomedicine because the enantiomers of a chiral molecule\textemdash{}its two non-superimposable mirror-image forms\textemdash{}can have different biological functionalities~\cite{Liu2023}.
Differentiating them is therefore essential, particularly through optical techniques such as circular dichroism and optical rotation. Nanophotonics offers a powerful way to improve chiral sensing because both molecular enantiomers interact differently with polarized light. This difference can be enhanced through a variety of nanophotonic structures with tailored electromagnetic fields~\cite{Warning2021, Im2024}.
Localized resonances in plasmonic nanoparticles can benefit circular dichroism spectroscopy thanks to field confinement and resonant absorption~\cite{Nesterov2016, Verma2025, Tadgell2025}.
High-index dielectric nanoparticles can also provide significant enhancement, with the added flexibility of supporting resonances that exhibit both electric and magnetic dipole character, which is important for the optimal interaction of incident light with neighboring chiral molecules~\cite{Raziman2019, Graf2019, Mohammadi2023}.
When arranged into periodic arrays as metasurfaces~\cite{Yoo2019}, they enable stronger field enhancements and greater tunability compared to single nanostructures~\cite{Garcia-Guirado2020, Katsantonis2022, Chen2020chiral, Tang2024, Erturan2025, Shakirova2025}.

Guided waves have received considerably less attention so far as a nanophotonic platform for chiral sensing compared to nanoparticles and metasurfaces.
The potential for chiral signal amplification through guided waves lies in mechanisms that are distinct compared to other approaches. Although field confinement is less pronounced in waveguides than in nanoparticles, guided waves can increase the optical path length because light can propagate through a molecular coating for longer distances when bound to a waveguide.
They can also enable additional enhancement through multipass interaction in ring resonators with high quality factors.
Furthermore, guided waves offer a realistic path to integrate polarization control and readout directly into an optoelectronic chiral sensor chip, which would enable deployment at points of interest for chiral biomarker detection or in-line quality control in the pharmaceutical industry.

A range of potential platforms exists to implement guided-wave chiral sensors. Propagating surface plasmon-polaritons at metal-dielectric planar interfaces~\cite{Droulias2019ACS, Venturi2023, Sun2024} and surface waves on one-dimensional dielectric photonic crystals~\cite{Pellegrini2017, Pellegrini2018} have been proposed for circular dichroism enhancement, although no experimental demonstrations have been reported to date.
In contrast to these surface-wave systems, dielectric waveguides with two-dimensional cross sections are more promising for integration into scalable chiral sensing devices.
The theoretical analysis of waveguides comprising chiral materials \textemdash{} also called chirowaveguides \textemdash{} started decades ago with studies of either perfectly conducting inner or outer boundaries~\cite{Eftimiu1989, Bacon1995, Bacon1997} or infinite claddings~\cite{Pelet1990, Qiu1994, Kamenetskii1996-JAP, Herman2001} to simplify mode analysis.
These foundational studies focused on fundamental aspects of wave propagation and did not yet consider their potential for realistic chiral sensing applications. Current integrated photonics technology offers a practical platform to implement such sensors.
Theory has previously addressed planar slab waveguides surrounded by chiral materials~\cite{Enriquez2023}, but waveguides with two-dimensional cross sections are more suitable for complex sensors. The first experimental efforts have used optical fibers, with promising demonstrations exploiting photonic crystal fibers~\cite{Schorn2023}, hollow-core fibers~\cite{Helfrich2026}, and fiber-based ring resonators~\cite{Vollmer2006}.
Micrometer-sized multimode optical fibers with low refractive-index contrast have also been proposed, including geometries with a chiral material core~\cite{Dezaki2025} or a chiral shell~\cite{Dezaki2021}.
An optical fiber coated with metal was likewise used to probe environmental chirality, leading to enantiomer-dependent wavelength shifts~\cite{Miliutina2021, Miliutina2024}.

For on-chip integration, the use of smaller waveguides is necessary~\cite{Vazquez2020} and potentially offers higher electromagnetic fields at the position of the chiral analytes, thereby increasing chiroptical effects. Recently, whispering-gallery modes in dielectric waveguides with subwavelength radii have been theoretically proposed for CD enhancement over more than two orders of magnitude using optical path length enhancement for circular cross sections~\cite{Tian2024}, whereas resonators with rectangular profiles have been predicted to enable chiral sensing through differential resonance shifts~\cite{nouriResonator}. Planar ridge waveguides with rectangular cross sections can support quasi-circularly polarized modes in the absence of chiral analytes~\cite{Sahib2022}, although their application to chiral sensing is still pending. Furthermore, guided waves open a separate avenue for enantioseparation due to chiral optical forces, an application that would benefit from a fundamental understanding of how waveguide modes are modified by the presence of chiral molecules.

Here, we provide the missing fundamental insights and design principles for waveguide-based chiral sensors by simulating dielectric waveguides of varying diameters and refractive indices interacting with nanoscale volumes of chiral analytes. We identify the combinations of waveguide parameters that maximize the chiroptical modification of the guided modes.
We consider two geometries of interest for cylindrical waveguides: 1) a dielectric waveguide core coated with a chiral material shell; and 2) a dielectric waveguide shell filled with a chiral core.
Our approach is based on an eigenmode solver capable of incorporating the chiral response of the analyte via the chirality parameter (also known as the Pasteur parameter) to extract optical rotation (OR) and circular dichroism (CD) from the chirality-induced splitting that appears between the effective indices of the guided modes. This approach, unlike full-wave simulations, is independent of the waveguide length, circumventing the need for OR and CD normalizations.
We link the origin of the chiral effective index splitting to chiral mode-coupling theory. The shell and core geometries exhibit similar qualitative optimal trends; however, the chiral-core geometry yields slightly stronger responses for the investigated parameters when normalized by chiral analyte volume.
Furthermore, both geometries exhibit chirality transfer effects, where an achiral waveguide mode acquires CD or OR through conversion of pure OR or CD from the chiral analyte, respectively.
Finally, we validate the 2D mode-solver results using 3D full-field simulations by relating the 2D splitting values to 3D optical rotation and circular dichroism, confirming the relevance of the chiral index splitting approach for practical sensors and as the basis for understanding more complex integrated devices.

\section{Principles of waveguides for chiral sensing\label{sec:charac}}

\begin{figure}[htbp]
\centering\includegraphics[width=.75\linewidth]{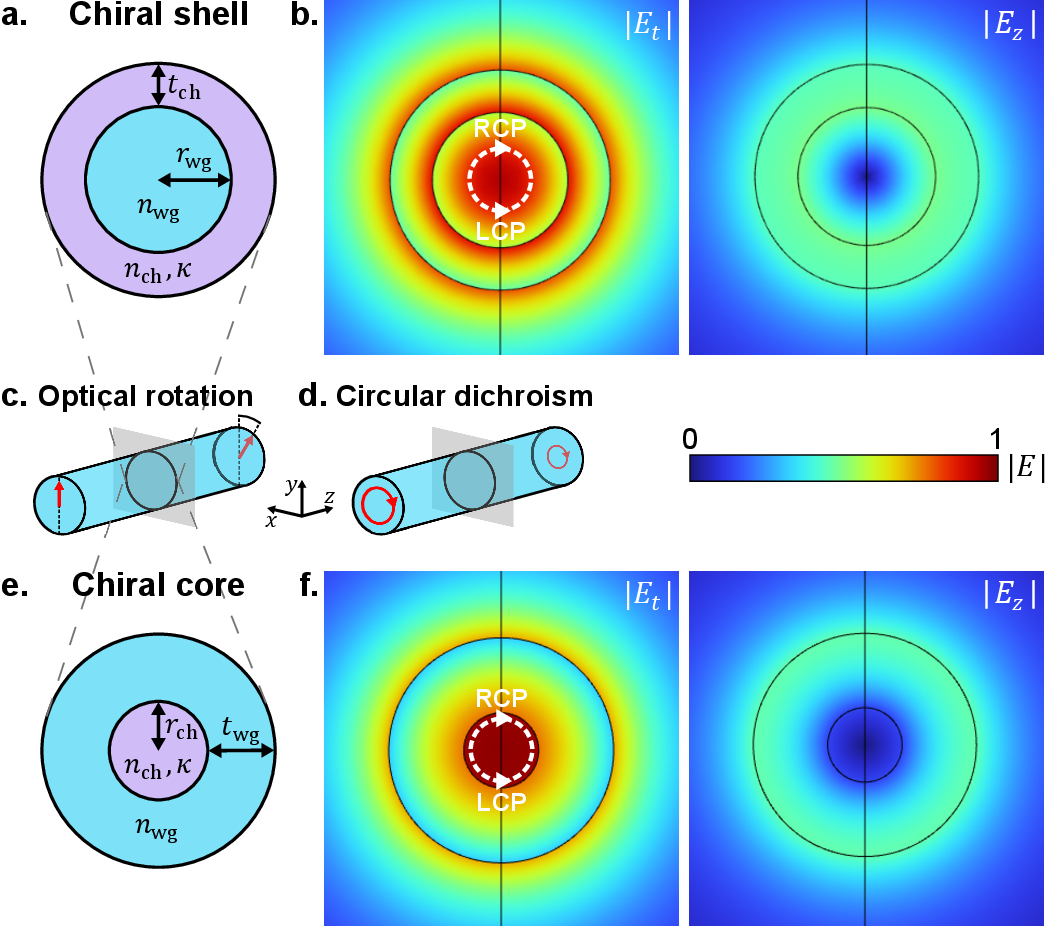}
\caption{\textbf{Dielectric waveguides for sensing of chiral analyte shells and cores}.
(a) Cylindrical waveguide with a chiral shell: $r_\mathrm{wg}$ and $n_\mathrm{wg}$ are the achiral waveguide core radius and index. The chiral shell of thickness $t_\mathrm{ch}$ has refractive index $n_\mathrm{ch}=1.4+0.01i$ and different chirality (or Pasteur) parameters $\kappa$.
(b) Transverse $|E_t|$ and longitudinal $|E_z|$ electric field profiles of the fundamental LCP and RCP modes for a chiral shell waveguide with $r_\mathrm{wg}=80$\,nm and $n_\mathrm{wg}=2$.
(c, d) Illustrations of optical rotation and circular dichroism. (e) Cylindrical waveguide with a chiral core: $t_\mathrm{wg}$ and $n_\mathrm{wg}$ are the thickness and index of the achiral waveguide shell. The chiral core of radius $r_\mathrm{ch}$ has the same refractive index and chirality parameter as in (a).
 (f) Electric field profiles for a chiral core waveguide with $t_\mathrm{wg}=80$\,nm and $n_\mathrm{wg}=2$. The field profiles are normalized to the maximum of the transverse field.
 }
\label{fig:schema_profiles}
\end{figure}

We consider cylindrical dielectric waveguides oriented along the $z$ axis, consisting of an achiral dielectric core or shell, and either a chiral shell or a chiral core, respectively (Figure ~\ref{fig:schema_profiles}). In both cases, the entire waveguide is embedded in air for simplicity with the cross sections in Figures\ \ref{fig:schema_profiles}a and \ref{fig:schema_profiles}e. Note that our approach can be applied to other straight waveguide geometries, while our results also hold qualitatively for waveguides surrounded by other homogeneous media or for waveguides on substrates that support linearly polarized degenerate modes. The vacuum wavelength remains constant throughout our study at $\lambda = 600\,\mathrm{nm}$.

To assess the relevance of field confinement in the analyte, we vary the achiral waveguide core radius $r_\mathrm{wg}$ --- or the achiral shell thickness $t_\mathrm{wg}$ for chiral core waveguides --- from $50$ to $200$\,nm, and sweep the refractive index of the achiral waveguide material $n_\mathrm{wg}$ between $1.5$ and $4$ (blue in Figures\ \ref{fig:schema_profiles}a and \ref{fig:schema_profiles}e).
For the chiral material (purple in the schematics), we fix the chiral shell thickness $t_\mathrm{ch}$ at $50$\,nm in most results --- or the core radius at $r_\mathrm{ch}=40$\,nm for chiral core waveguides --- and set the achiral part of the refractive index to $n_\mathrm{ch}=1.4+0.01i$, which includes molecular absorption leading to losses.

The analyte material chirality for isotropic molecular distributions is given by the chirality parameter $\kappa$, also known as Pasteur parameter, assuming constitutive relations $\mathbf{D}= \epsilon_r\epsilon_0\mathbf{E}-i\frac{\kappa}{c}\mathbf{H}$ and $\mathbf{B}=i\frac{\kappa}{c}\mathbf{E}+\mu_r\mu_0\mathbf{H}$, where $\mathbf{E}$ and $\mathbf{D}$ are the electric field and displacement, $\mathbf{H}$ and $\mathbf{B}$ are the magnetic field and induction, $\epsilon_r$ and $\mu_r$ are the relative permittivity and permeability, $\epsilon_0$ and $\mu_0$ are the corresponding free-space parameters, and $c$ is the speed of light in vacuum.
We utilize complex chirality parameters on the order of $10^{-4}-10^{-2}$. Although some of these values are larger than typical in chiral molecules, they provide numerical robustness while exhibiting the same expected trends for the chiroptical effects than lower chirality parameters (see Methods).

The eigenmodes of the resulting \emph{chiral} waveguides are left- and right-handed circularly polarized (LCP and RCP) modes. They can be interpreted as a superposition of the degenerate \emph{achiral} waveguide $\mathrm{HE}_{11}$ modes with perpendicular linear polarizations. The chiral mode field profiles are represented in Figure\ \ref{fig:schema_profiles}b for the chiral shell waveguide and Figure\ \ref{fig:schema_profiles}f for the chiral core waveguide. The transverse field $\left| E_t \right|$ is discontinuous at the interfaces due to the refractive index contrast. The phase difference between $E_x$ and $E_y$ at the center of these profiles (not shown in Figure\ \ref{fig:schema_profiles}) is $\pi/2$ and $-\pi/2$ for the RCP and LCP modes, respectively. The transverse field therefore rotates as the modes propagate through time and space, as indicated by the dashed white arrows in Figures\ \ref{fig:schema_profiles}b and \ref{fig:schema_profiles}f.
The longitudinal field component ($E_z$) is not negligible, and its modulus exhibits a minimum at the center.

In achiral cylindrical waveguides, the $\mathrm{HE}_{11}$ modes, or their LCP and RCP superpositions, have identical effective indices due to rotational symmetry. In contrast, chiral materials lift this degeneracy, resulting in different effective indices for LCP and RCP --- a \emph{chiral index splitting}. 
For the special case of a homogeneous chiral medium (i.e., in the absence of a waveguide geometry), a plane wave experiences a difference in refractive indices for LCP and RCP given by $\Delta n=2\kappa$: a purely real chirality parameter thus produces OR (circular birefringence), whereas a purely imaginary $\kappa$ leads to CD. Analogously, a chiral material in a waveguide induces a splitting between the complex effective indices of the LCP and RCP modes, which can be expressed as $\Delta n_\mathrm{eff}=2\kappa_\mathrm{eff}$, where $\kappa_\mathrm{eff}$ is an \emph{effective chirality parameter} of the guided modes that must generally be determined numerically. Consequently, the effects of chirality can be evaluated through the \emph{chiral effective index splitting} $\Delta n_\mathrm{eff}$ produced by the introduction of $\kappa$ in the shell or core material. 

OR and CD are typically used in chiral sensing to quantify the effect of chirality on the propagation of electromagnetic waves. Optical rotation (OR, Figure\ \ref{fig:schema_profiles}c) measures the rotation angle imparted to the polarization of a linearly polarized wave upon propagation through a chiral material (or waveguide). Circular dichroism (CD, Figure\ \ref{fig:schema_profiles}d) is the difference in absorption or transmission between the two circular polarizations after propagation. Our effective index approach can predict both CD and OR for any complex chirality parameter without assuming any dominant real or imaginary character. The chiral effective index splitting will be directly related to the experimentally measurable CD and OR in a later section.

We simulate all waveguides using the rigorous finite element method via the electromagnetic simulation software COMSOL Multiphysics.
We use an eigenmode solver to obtain effective indices and field profiles in 2D simulations of the waveguide cross sections (gray planes in Figures\ \ref{fig:schema_profiles}c and \ref{fig:schema_profiles}d). The calculation of chiral effective index splittings using a mode solver is a computationally efficient method that yields results that are independent of the waveguide length, circumventing the need for normalization typical of approaches that rely on optical chirality enhancement alone~\cite{Tang2010, Vazquez2020, Mohammadi2021}, and directly yielding an effective chirality parameter that can be compared with the values for the corresponding homogeneous chiral medium. We incorporate the analyte's chirality parameter into the simulations by adding adequate terms to the wave equations in COMSOL, as detailed in Supporting Section 3. The entire 2D simulation domain is meshed using triangles symmetrically about the $y$ axis to avoid numerical inaccuracies arising from the electromagnetic asymmetry of the chiral structure~\cite{Lee2018}. The effective indices of the two fundamental modes are then computed for each waveguide size and index.

To corroborate the validity of the 2D mode-solver simulations, we also carry out 3D simulations using a finite section of the waveguides with tetrahedral mesh volume elements symmetrized in the same manner as the 2D simulations. Wave transmission is evaluated through ports at the ends of the waveguides in Figures\ \ref{fig:schema_profiles}c and \ref{fig:schema_profiles}d, then translated into OR and CD values. We evaluate OR after an initially excited linearly polarized $\mathrm{HE}_{11}$ mode propagates over a $2.5$\,{\textmu}m length of the waveguides, whereas CD is calculated via the different attenuation of LCP and RCP $\mathrm{HE}_{11}$ modes (see details in Methods). 

\section{Dielectric waveguide with a chiral shell\label{sec:shell}}

\begin{figure}[htbp]
\centering\includegraphics[width=\linewidth]{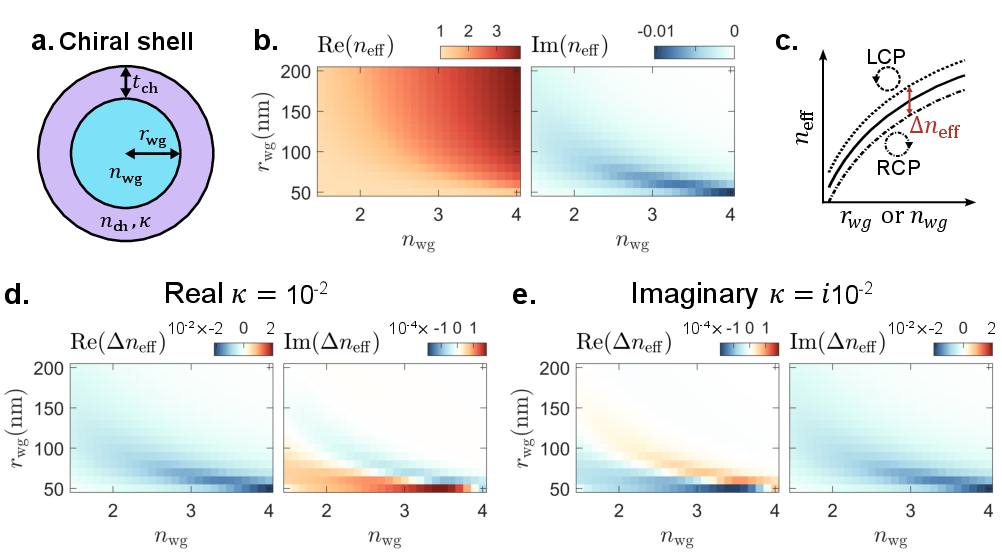}
\caption{\textbf{Chiral effective index splitting in a dielectric waveguide with a chiral shell}. (a) Cylindrical achiral waveguide with a chiral material coating (as in Figure\ \ref{fig:schema_profiles}a). (b) Waveguide dispersion as a function of waveguide core radius $r_\mathrm{wg}$ and index $n_\mathrm{wg}$ for an achiral shell of thickness $t_\mathrm{ch}=50$\ nm. (c) Representation of chiral effective index splitting ($\Delta n_\mathrm{eff}$) between left- and right-handed circularly polarized modes (dotted and dash-dotted lines) around the achiral mode dispersion (solid line). (d, e) Real and imaginary parts of $\Delta n_\mathrm{eff}$ for two chirality parameters of the shell: (d) purely real $\kappa=10^{-2}$ and (e) purely imaginary $\kappa=10^{-2}i$.}
\label{fig:shell_maps}
\end{figure}

To examine the induction of chirality on the waveguides, we need the splitting $\Delta n_\mathrm{eff}$ between the effective indices of the LCP and RCP guided modes.
We begin with an achiral shell with $\kappa=0$ (Figure\ \ref{fig:shell_maps}a) for core radii $r_\mathrm{wg}$ ranging from 50 to 200 nm, and indices $n_\mathrm{wg}$ from 1.5 to 4.
The dispersion of the achiral $\mathrm{HE}_{11}$ degenerate modes in Figure\ \ref{fig:shell_maps}b shows that the real part of the effective index (left panel) increases with the waveguide core index and radius, as expected for cylindrical waveguides with stronger mode confinement.
The imaginary part of the effective index (right panel) is maximum for the highest waveguide core index and the smallest radius because absorption occurs in the lossy shell: higher core indices confine the field in the core, whereas smaller core radii push the field into the outer lossy shell. For smaller $n_\mathrm{wg}$ values, maximum losses occur for larger $r_\mathrm{wg}$ due to the variation in the field distribution of the mode profiles: as the waveguide core radius increases, its refractive index needs to decrease to avoid localizing the field solely in the core and bypassing the lossy shell. 

When chirality is introduced, the LCP and RCP modes split around the achiral effective index value (Figure\ \ref{fig:shell_maps}c). We evaluate this chiral splitting, $\Delta n_\mathrm{eff}$, for purely real and imaginary chirality parameters ($\kappa=10^{-2}$ in Figure\ \ref{fig:shell_maps}d and $\kappa=10^{-2}i$ in Figure\ \ref{fig:shell_maps}e). These two cases represent the two fundamental chiroptical effects: similarly to homogeneous media, real $\kappa$ induces a (dominantly) real $\Delta n_\mathrm{eff}$, leading to OR, whereas imaginary $\kappa$ induces a dominantly imaginary $\Delta n_\mathrm{eff}$, leading to CD.
In both cases, $\Delta n_\mathrm{eff}$ reaches close to twice the chirality parameter of the shell ($2\kappa$) for high core indices and small radii (bottom right of the maps). As this value is expected for an infinite homogeneous material under plane wave illumination, it demonstrates that waveguides with a nanometric chiral shell provide efficient field confinement for chiroptical effects with much smaller analyte volumes than would be possible with conventional free-space optics.

The similarity between the effective index splitting maps for real and imaginary chirality parameters is evident when comparing Figures\ \ref{fig:shell_maps}d and \ref{fig:shell_maps}e: the real part of the splitting for a real $\kappa$ mirrors the imaginary part for an imaginary $\kappa$, while the imaginary part of the splitting for a real $\kappa$ is the opposite of the real splitting for an imaginary $\kappa$.
For purely real or purely imaginary $\kappa$, the chiral splitting is predominantly real or imaginary, respectively: the real and imaginary parts of $\Delta n_\mathrm{eff}$ are two orders of magnitude larger than their respective imaginary and real counterparts.
The dominant chiral effective index splittings (left in Figure\ \ref{fig:shell_maps}d and right in Figure\ \ref{fig:shell_maps}e) follow the losses in the achiral dispersion (Figure\ \ref{fig:shell_maps}b, right) because the origin of losses and chirality are located in the same chiral portion of the structure in the absence of core losses.

Interestingly, the chiral index splitting approach allows us to identify cross terms that are absent for plane waves in homogeneous media and are due to the more complex electromagnetic fields around waveguides coupling with the magnetoelectric response of the chiral analyte. 
Focusing on the smaller cross-term chiroptical effects, the appearance of imaginary mode splitting for real $\kappa$ (and conversely, real mode splitting for imaginary $\kappa$) is reminiscent of chirality transfer in other nanophotonic systems. For plasmonic and dielectric nanoparticles surrounded by chiral molecules, the chiral analyte can imprint part of its chiroptical response to an achiral resonator~\cite{Govorov2010, Mohammadi2023, Garcia-Guirado2020} due to magnetoelectric coupling through enhanced evanescent fields. These structures enable the observation of CD due to a predominantly real chirality parameter that would otherwise lead to OR. Similarly, for waveguides, their evanescent electric and magnetic fields can result in chirality transfer effects into the guided modes. The cross terms in our results show a sign change as $r_\mathrm{wg}$ and $n_\mathrm{wg}$ vary from low to high values, indicating a crossing of the chiral mode dispersions at the line of zero $\Delta n_\mathrm{eff}$ (white pixels between the red and blue areas in Figure\ \ref{fig:shell_maps}d, right panel, and Figure\ \ref{fig:shell_maps}e, left panel). This change of sign could be interpreted as the counterpart of effective chirality parameter resonances in metasurfaces and resonant nanoparticles, where chirality transfer creates an imaginary $\kappa_\mathrm{eff}$ with a Lorentzian shape around the resonance, for real material $\kappa$.

\begin{figure}[!b]
\centering\includegraphics[width=.7\linewidth]{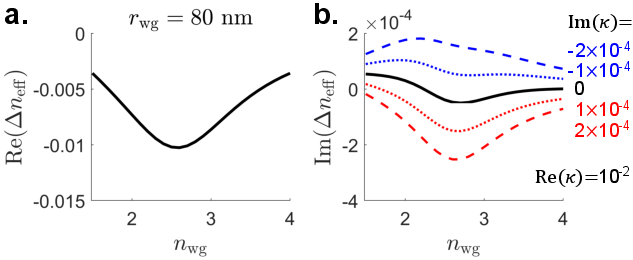}
\caption{\textbf{Evolution of chirality transfer for complex chirality parameters $\kappa$}. (a, b) Real and imaginary parts of the effective index splitting for a chiral shell waveguide using the 2D mode solver as a function of the waveguide core index $n_\mathrm{wg}$ for radius $r_\mathrm{wg}=80$\,nm, shell thickness $t_\mathrm{ch}=50$\,nm. The complex chirality parameter varies: $\kappa=10^{-2}$ (solid black line), $10^{-2}+10^{-4}i$ (dotted red line), $10^{-2}-10^{-4}i$ (dotted blue line), $10^{-2}+2\times10^{-4}i$ (dashed red line), and $10^{-2}-2\times10^{-4}i$ (dashed blue line).
Due to the negligible changes in the real part of the chiral mode splitting for different imaginary parts of $\kappa$, the curves appear superimposed in the left panel.
}
\label{fig:shell_kappas}
\end{figure}

To better understand the impact of chirality transfer on the chiral effective index splitting, we evaluate $\Delta n_\mathrm{eff}$ for complex values of the chirality parameter with a constant real part $\mathrm{Re}(\kappa)=10^{-2}$ and a varying but small imaginary part $|\mathrm{Im}(\kappa)|\leq 2\times10^{-4}$ (Figure\ \ref{fig:shell_kappas}).
We observe a large and nearly unchanged real part of the splitting, with overlapping curves in Figure \ref{fig:shell_kappas}a, as its variations due to chirality transfer from $\mathrm{Im}(\kappa)$ are negligible on this scale compared to the direct effect of $\mathrm{Re}(\kappa)$.  In contrast, chirality transfer is clearly visible via the imaginary part of the splitting for real $\kappa=10^{-2}$ (black curve in Figure\ \ref{fig:shell_kappas}b), including a sign change as a function of core index $n_\mathrm{wg}$.
As the magnitude of $\mathrm{Im}(\kappa)$ increases to $10^{-4}$ (dotted lines), and then to $2\times 10^{-4}$ (dashed lines), its direct contribution to the imaginary part of the splitting increases accordingly, towards positive or negative values depending on the sign of $\mathrm{Im}(\kappa)$. This direct effect then gradually overcomes and dominates the chirality transfer contribution.

\begin{figure}[!t]
\centering\includegraphics[width=1.0\linewidth]{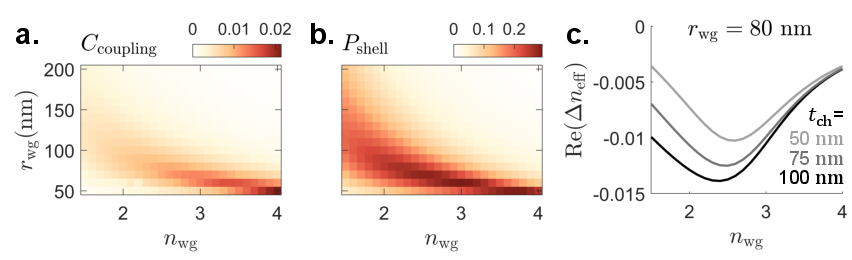}
\caption{\textbf{Relation between chiral effective index splitting, chiral coupling, and field confinement in chiral shell waveguides}. (a) Chiral coupling coefficient $C_\mathrm{coupling}$ between the achiral modes for a chiral shell waveguide with chirality parameter $\kappa= 10^{-2}$. (b) Power fraction in the chiral shell $P_\mathrm{shell}$. (c) Real part of the effective index splitting as a function of achiral core index $n_\mathrm{wg}$ with radius $r_\mathrm{wg}=80$\,nm and chirality parameter $\kappa=10^{-2}$, for shell thicknesses $t_\mathrm{ch}=50$ (light grey), $75$ (dark grey), and $100$\,nm (black).}
\label{fig:shell_coupling}
\end{figure}

To gain analytical insight into these waveguide chiroptical effects, chiral modes can be described using coupled-mode theory, which relates achiral modes through chiral coupling coefficients ($C_\mathrm{coupling}$) calculated via overlap integrals of achiral field profiles over the chiral material~\cite{Pelet1990}:
\begin{equation}
    C_\mathrm{coupling} = i \iint_{S_{ch}} \omega \frac{\kappa}{c} (\mathbf{h}^\ast_1 . \mathbf{e}_2 - \mathbf{e}^\ast_1 . \mathbf{h}_2) dS,
    \label{eq:Pelet}
\end{equation}
where $\mathbf{e}_i$ and $\mathbf{h}_i$ ($i$ = 1, 2) are the electric and magnetic field profiles of both perpendicular achiral $\mathrm{HE}_{11}$ modes, $\omega$ is the mode angular frequency, and $S_{ch}$ is the surface of the perturbed structure including the chiral material (\emph{i.e.}, the chiral shell, purple in Figure\ \ref{fig:schema_profiles}a). The modes in Equation \eqref{eq:Pelet} are normalized by their overlap integral over the entire simulation domain $\iint_{S_{tot}} (\mathbf{e}_{m} \times \mathbf{h}_{n}^\ast + \mathbf{e}_{n}^\ast \times \mathbf{h}_{m})\cdot\hat{z} dS$.
We calculate this chiral coupling coefficient for $\kappa=10^{-2}$ with varying $r_\mathrm{wg}$ and $n_\mathrm{wg}$ (Figure \ref{fig:shell_coupling}a). By comparing it to the chiral effective index splitting for the same structure (Figure \ref{fig:shell_maps}d, left), it is clear that $C_\mathrm{coupling}$ matches almost exactly the real part of $\Delta n_\mathrm{eff}$, which is the dominant chiral effect in this situation.

We compare this chiral coupling coefficient with the power fraction in the chiral shell to assess whether the impact of chirality is only due to field distribution in the structure or to a more complex process such as mode coupling (Figure\ \ref{fig:shell_coupling}b). The confinement is calculated using
$P_\mathrm{shell}=\frac{\int_{S_\mathrm{ch}} S_z dS}{\int_{S_\mathrm{tot}}  S_z dS}$,
which is the ratio between the integral of the real part of the $z$ component of the Poynting vector $S_z=\frac{1}{2} \mathrm{Re} \left(\mathbf{E}\times \mathbf{H}^* \right)_z$ in the chiral shell and in the entire cross section.
The shell power fraction (Figure\ \ref{fig:shell_coupling}b) shows a similar trend to the chiral coupling coefficient (Figure\ \ref{fig:shell_coupling}a); however, $C_\mathrm{coupling}$ shows a much better match with $\mathrm{Re}(\Delta n_\mathrm{eff})$ (Figure\ \ref{fig:shell_maps}d, left), indicating that the influence of chirality on a waveguide mode cannot be fully attributed to the power fraction carried within the chiral material. Instead, the physics of mode-coupling and the complex local electric and magnetic fields associated with the modes must be considered to fully capture the details of chiroptical effects along waveguides.

Nevertheless, the mode overlap with the chiral analyte does influence the strength of the chiral splitting as evidenced by its dependence on the chiral shell thickness. We compare the real part of the effective index splitting for thicknesses $t_\mathrm{ch}=50$\,nm (Figure\ \ref{fig:shell_coupling}c, light grey), $75$\,nm (dark grey), and $100$\,nm (black). For a larger amount of chiral material, the achiral waveguide core index $n_\mathrm{wg}$ that yields maximum splitting shifts towards lower indices as the shell thickness increases due to the change in field confinement: as the shell thickens, the core index needs to decrease to keep maximizing the fields in the outer chiral shell by lowering the confinement. A similar trend is observed when the achiral core radius increases (Figures \ref{fig:shell_maps}d and \ref{fig:shell_maps}e, left and right panels, respectively).

\section{Dielectric waveguide with a chiral core\label{sec:core}}

\begin{figure}[!t]
\centering\includegraphics[width=\linewidth]{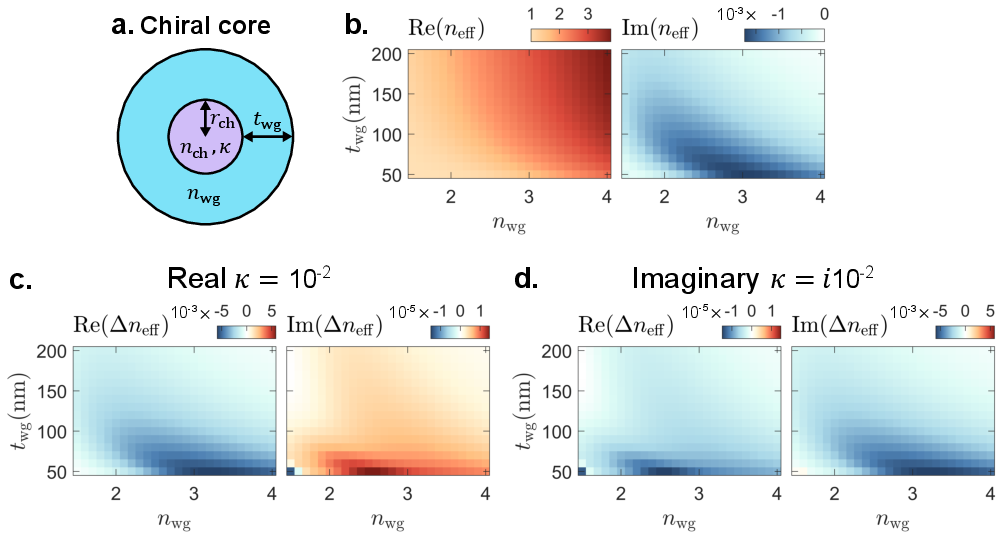}
\caption{\textbf{Chiral effective index splitting in a chiral core waveguide}. (a) Cross section of a cylindrical waveguide with achiral shell and chiral core (same as Figure\ \ref{fig:schema_profiles}e). (b) Waveguide dispersion without chirality ($\kappa=0$) for core radius $r_\mathrm{ch}=40$\,nm as a function of waveguide shell thickness $t_\mathrm{wg}$ and index $n_\mathrm{wg}$. (c, d) Real and imaginary parts of the effective index splitting for two chirality parameters in the core: (c) purely real $\kappa=10^{-2}$, and (d) purely imaginary $10^{-2}i$. The splitting for $t_\mathrm{wg}=50$\,nm and $n_\mathrm{wg}=1.5$ and 1.6 in the right panel of (c) and left panel of (d) are outlier points arising from very weakly confined modes highly sensitive to numerical artifacts.}
\label{fig:core_maps}
\end{figure}

We evaluate the possible advantages of an increased modal overlap with the chiral analyte by considering a waveguide with a chiral core. Similarly to the chiral shell waveguide, we calculate the chiral splitting that occurs between the effective indices $n_\mathrm{eff}$ of LCP and RCP modes of a chiral core waveguide when $\kappa$ is introduced at the center (Figure\ \ref{fig:core_maps}a). This complementary geometry is often considered in sensor implementations with fiber optics and integrated photonics, e.g., with a chiral liquid flowing through a hollow-core fiber or a slot waveguide.

First, we examine the dispersion of the achiral, degenerate $\mathrm{HE}_{11}$ modes with achiral core filling (Figure\ \ref{fig:core_maps}b). The waveguide shell has thickness $t_\mathrm{wg}$ ranging from 50 to 200 nm, and refractive index $n_\mathrm{wg}$ varying from 1.5 to 4. As in the chiral shell case, the real part of the effective index increases with mode confinement (Figure\ \ref{fig:core_maps}b, left), which is enhanced by increasing both the waveguide shell index and thickness. The imaginary part of the effective index also exhibits a similar trend in the shift of its maximum (Figure\ \ref{fig:core_maps}b, right). However, its overall shape differs from that of the chiral shell waveguide. 
This difference arises from the distinct field distribution in a chiral core waveguide: the material loss is located in the core, which has a fixed achiral part of the refractive index $n=1.4$, lower than all waveguide shell indices. As a result, the mode profile is altered (Figure\ \ref{fig:schema_profiles}f) and thus evolves differently with $n_\mathrm{wg}$ and $t_\mathrm{wg}$ compared to the chiral shell case.

We introduce chirality into the core and quantify the chiral effective index splitting $\Delta n_\mathrm{eff}$ for chirality parameters $\kappa=10^{-2}$ (Figure\ \ref{fig:core_maps}c) and $\kappa=i10^{-2}$ (Figure\ \ref{fig:core_maps}d) as a function of waveguide shell thickness $t_\mathrm{wg}$ and index $n_\mathrm{wg}$.
Similar to the achiral dispersion, the maximum chiral splitting shifts towards smaller $n_\mathrm{wg}$ when $t_\mathrm{wg}$ increases, following the evolution of the mode confinement. 
However, the splitting maps differ in shape from those of chiral shell waveguides because of their different field distributions.
The real part of the effective index splitting dominates for real $\kappa$ (Figure\ \ref{fig:core_maps}c, left), whereas the imaginary part dominates for imaginary $\kappa$ (Figure\ \ref{fig:core_maps}d, right) by two orders of magnitude, as expected for the direct effect of the chiral analyte on the waveguide modes. The shape of these dominant splittings is also similar to the imaginary part of the achiral dispersion: maximum splitting occurs at the same parameters as maximum effective loss, which can be explained by the spatial overlap of the lossy and chiral regions, as in the case of the chiral shell waveguide.
Chiral core waveguides also exhibit chirality transfer, as evidenced by the cross terms of the effective index splitting.
Unlike in chiral shell waveguides, however, these contributions do not change sign across the investigated parameter space: for a fixed, positive real $\kappa$, the imaginary part of the splitting maintains a constant sign for all considered waveguide shell thicknesses and indices (Figure\ \ref{fig:core_maps}c, right), whereas for a positive imaginary $\kappa$, the real part maintains the opposite sign (Figure\ \ref{fig:core_maps}d, left).

The modes of the chiral shell waveguides exhibit 
stronger chiroptical responses than chiral core waveguides, reaching larger mode splittings and consequently higher OR and CD values.
However, depending on the specific application, these quantities may need to be normalized by the volume of chiral material for a fair comparison.
The largest real part of the effective index splitting occurs for a 50-nm-thick chiral shell on a 50-nm-thick dielectric core, which amounts to a $2.36\times 10^{-3}$\,{\textmu}m\textsuperscript{2} cross section of chiral material (75\% of the total waveguide cross section). For the chiral core, the largest real part of the index splitting value occurs for a 40-nm chiral core radius and a 50-nm dielectric shell, when the chiral material only fills $0.5\times 10^{-3}$\,{\textmu}m\textsuperscript{2} (20\% of the total).
Normalizing the maximum effective index splitting by the chiral material cross-sectional area yields comparable values of approximately 0.008,{\textmu}m\textsuperscript{-2} for the chiral shell and 0.01,{\textmu}m\textsuperscript{-2} for the chiral core, with a slight advantage for the chiral core.
The most suitable configuration for chiral sensing therefore depends on the available chiral analyte volume, fabrication constraints, and measurement sensitivity for both geometries.

\section{Comparison with propagation in 3D\label{sec:2D_3D}}

\begin{figure}[!t]
\centering\includegraphics[width=.75\linewidth]{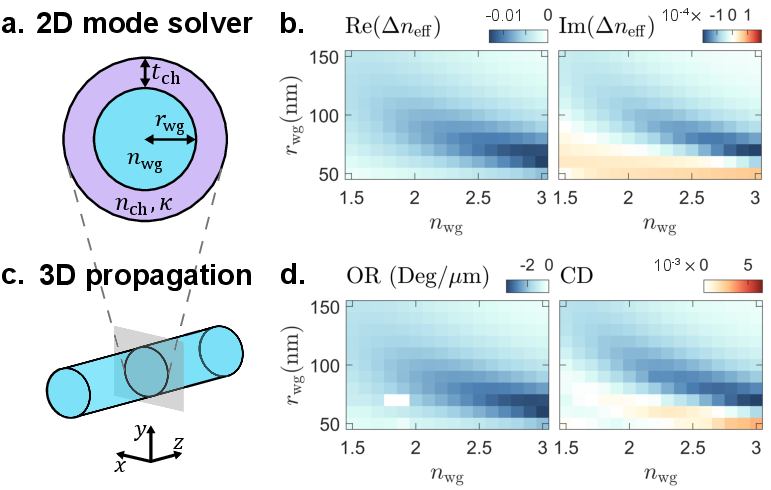}
\caption{\textbf{Comparison of chiral splitting using 2D and 3D methods}. (a) Chiral shell waveguide cross section used in 2D mode-solver simulations. (b) Real and imaginary parts of the effective index splitting $\Delta n_\mathrm{eff}$ between the two chiral modes obtained from 2D simulations. (c) Configuration for the same structure in 3D full-wave simulations. (d) Optical rotation and circular dichroism values from 3D simulations for a 2.5-\,{\textmu}m-long waveguide section.
Data at $r_\mathrm{wg}=70$\,nm and $n_\mathrm{wg}=1.8$ and 1.9 are omitted in white due to numerical artifacts. In both methods, the shell has thickness $t_\mathrm{ch}=50$\,nm and chirality parameter $\kappa=10^{-2}+i10^{-4}$.}
\label{fig:2D_3D}
\end{figure}

To validate the 2D mode-solver results and enable the design of other integrated photonics configurations, we calculate OR and CD using 3D numerical simulations for a finite $2.5$-\,{\textmu}m-long section of the chiral shell waveguide (Figure\ \ref{fig:2D_3D}a and \ref{fig:2D_3D}c). This length is sufficient to observe chiroptical effects using a complex chirality parameter ($\kappa=10^{-2} + i10^{-4}$), representative of realistic materials exhibiting stronger OR than CD away from a molecular electronic transition.
The chiral effective index splitting obtained with the 2D mode solver (Figure\ \ref{fig:2D_3D}b) can be directly related to the OR and CD values in 3D propagation simulations (Figure\ \ref{fig:2D_3D}d), as described next.

Optical rotation is the change in the angle of a linearly polarized input after propagation through the waveguide, which we divide by the propagation length (Figure\ \ref{fig:schema_profiles}c). We calculate it in our 3D simulations from the power transferred from a horizontally to a vertically linearly polarized mode:
\begin{equation}\label{eq:OR_calc}
    \mathrm{OR}=\frac{1}{l}\mathrm{arctan}\left(\sqrt{ \frac{T_{H\rightarrow V}}{T_{H\rightarrow H}} }\right),
\end{equation}
where $T_{H\rightarrow V}$ is the transmittance from the horizontally to the vertically polarized mode, $T_{H\rightarrow H}$ is the transmittance from horizontal to horizontal polarization, and $l$ is the propagation length. These transmittances are evaluated using ports in our simulations.
Considering circularly polarized modes as complex superpositions of horizontally and vertically polarized modes, the OR calculated in Equation\ \eqref{eq:OR_calc} is directly related to the real part of the 2D effective index splitting through:
\begin{equation}\label{eq:Dn_OR}
    \mathrm{Re}(\Delta n_\mathrm{eff}) = \mathrm{Re}(n_\mathrm{eff,RCP}) - \mathrm{Re}(n_\mathrm{eff,LCP}) = \frac{\lambda}{\pi}\mathrm{OR},
\end{equation}
where $\lambda$ is the wavelength of the electromagnetic excitation.

Circular dichroism is the difference in transmittance between LCP and RCP modes over the same waveguide length (Figure\ \ref{fig:schema_profiles}d):
\begin{equation}\label{eq:CD_T}
    \mathrm{CD} = \frac{T_\mathrm{RCP}-T_\mathrm{LCP}}{\mathrm{DOCP}}
\end{equation}
where $T_\mathrm{RCP}$ and $T_\mathrm{LCP}$ are the transmittances of the right- and left-handed circularly polarized modes, respectively, and $\mathrm{DOCP}$ is the degree of circular polarization (\emph{i.e.}, the normalized fourth Stokes parameter) at the center of the waveguide.
We excite a circularly polarized mode by coherently superposing $\mathrm{HE}_{11}$ modes with orthogonal transverse linear polarizations. 
After propagation through the waveguide, we determine its transmittance from the transmittances of the two linearly polarized modes recorded by the exit ports. Although the effectively injected modes exhibit $\mathrm{DOCP} \approx 1$ in most simulations, dividing CD by the DOCP accounts for any 
possible deviations in the polarization orientations of the linearly polarized modes generated by COMSOL that may result in an elliptical rather than circular excitation polarization upon superposition.
Considering that a mode attenuates exponentially with the imaginary part of the effective index as $T=\left(e^{- \mathrm{Im}(n_\mathrm{eff}) \frac{2\pi l}{\lambda}}\right)^2$, where $T=(T_\mathrm{RCP}+T_\mathrm{LCP})/2$ is the average transmittance, the link between the imaginary part of the effective index splitting and CD can be written as:
\begin{equation}\label{eq:Dn_CD}
    \mathrm{Im}(\Delta n_\mathrm{eff})=\frac{\lambda}{4\pi l} \left( \mathrm{ln}\left(T+\frac{\mathrm{CD}}{2}\right) - \mathrm{ln}\left(T-\frac{\mathrm{CD}}{2}\right) \right).
\end{equation}

The close agreement between the 2D and 3D simulations in Figure \ref{fig:2D_3D} supports the validity of our approach. The maximum of the real part of the effective index splitting in the 2D simulations, occurring at $r_\mathrm{wg}=60$\,nm and $n_\mathrm{wg}=3$, corresponds to maximum OR in the 3D simulations (Figures\ \ref{fig:2D_3D}b and \ref{fig:2D_3D}d, left panels). 
These OR values yield indeed the same chiral splitting through Equation\ \eqref{eq:Dn_OR} in Supporting Figure\ S1.
The CD values from the 3D simulations (Figure\ \ref{fig:2D_3D}d, right) also match the imaginary part of the effective index splitting from 2D mode solver (Figure\ \ref{fig:2D_3D}b, right) for intermediate to large waveguide radii $r_\mathrm{wg}$ and refractive indices $n_\mathrm{wg}$, reproducing the sign change observed in the effective index. The corresponding effective index splitting retrieved from the CD results in 3D simulations using Equation\ \ref{eq:Dn_CD} closely matches the effective index splitting from 2D simulations (Supporting Figure S1). For low $n_\mathrm{wg}$ and small $r_\mathrm{wg}$, CD returns to positive values (lower left part of Figure \ref{fig:2D_3D}d, right), which we attribute to the different boundary conditions in 2D and 3D simulations (see details in Methods). In this regime, modes are weakly confined, rendering them more sensitive to changes in the domain far from the waveguide. Finally, we also find similar agreement between 2D and 3D simulations for chiral core waveguides in Supporting Figure S2.

\section{Conclusion}
Waveguiding is a promising approach for chiral sensing due to its potential for signal enhancement via in-plane and multipass propagation. The reported chiroptical effects for simple waveguides are similar in magnitude to those in conventional bulk measurements, despite the use of much smaller analyte volumes, suggesting that integration with resonators could further increase sensitivity. We employed numerical simulations to study two fundamental geometries for chiral sensing: a cylindrical dielectric waveguide coated with a shell or filled with a core of homogeneous chiral material.
By considering complex chirality parameters, our approach provides a unified description of optical rotation and circular dichroism, extending beyond treatments of circular dichroism based solely on optical chirality enhancement and the assumption of a purely imaginary chirality parameter.

The chiroptical effects, quantified by the complex effective index splitting, are generally strongest for small waveguides with high refractive indices. For a fixed diameter, on the other hand, we found an optimal waveguide refractive index that maximizes chiral mode splitting. Analyzing the real and imaginary parts of the chiral splitting also revealed smaller cross terms due to chirality transfer, which mediates the interconversion between optical rotation and circular dichroism through the local electric and magnetic fields.
We showed that the impact of analyte chirality on the guided modes is better described by the chiral coupling coefficient derived from mode-coupling theory than by the power fraction in the chiral material, demonstrating that field confinement is not the only factor that influences guided-wave chiroptical effects.
Comparisons between waveguide geometries for chiral sensing should account for the amount of chiral material, for instance by normalizing the chiroptical response to the analyte volume or the fraction of the waveguide occupied by the analyte. For example, although our chiral shell waveguides show stronger effects than chiral core waveguides, they also contain a larger analyte volume.

Finally, we compared effective index splitting obtained from 2D eigenmode solutions of the waveguide cross section to experimentally observable OR and CD values extracted from 3D full-wave simulations, leading to excellent agreement between both methods. The validation and availability of both solvers will enable the accurate modeling of realistic waveguides incorporating substrates, couplers, or bends.

Our study thus provides both the theoretical basis for understanding waveguide-based chiral sensing in fundamental geometries and the necessary toolset to design more complex photonic integrated circuits that exploit coupled waveguides, interferometers, or ring resonators to further enhance chiroptical signals. 

\section*{Methods}\label{sec:methods}

We perform numerical simulations using the Wave Optics module of COMSOL Multiphysics. The material electromagnetic characteristics in the various simulation domains and the boundary conditions are defined in the Electromagnetic Waves, Frequency Domain physics node. In both 2D and 3D simulations, the wave equations in the chiral material are modified to include chiral terms~\cite{Wu2023}, as detailed in Supporting Section 3.
Note that in 2D simulations, COMSOL orders the modes by effective index, so that mode 1 may not refer to the same circular polarization for all parameters. Mode ordering thus needs to be carefully checked before calculating effective index splittings, since they are obtained through the difference of both mode effective indices.
Regarding accuracy, numerical errors can lead to variations in effective index that can be evaluated in an achiral structure by calculating the effective index splitting between both $\mathrm{HE}_{11}$ modes, which should be zero for these degenerate modes. The real part of this effective index splitting can, for example, reach values of the order of $10^{-6}$ in the 2D simulation configurations used in this work. This noise could be lowered by increasing domain resolution or size at the cost of simulation time. Instead, we employed relatively large chirality parameters in order to prevent confusion between chiral effects and numerical errors, while maintaining acceptable simulation times. 

\subsection*{2D mode solver}
We construct two-dimensional waveguide cross sections according to Figures\ \ref{fig:schema_profiles}a and \ref{fig:schema_profiles}e, centered in a square simulation domain. The domain size is adapted to the waveguide radius so that it is surrounded by 1\,{\textmu}m of vacuum on each side. 700\,nm-thick perfectly matched layers (PMLs) are defined on the outer sides of the square domain. Note that the use of PMLs may influence the imaginary part of the effective index for weakly confined modes, as they can add a lossy contribution.
We employ a triangular mesh with mirror symmetry with respect to the $x=0$ plane to avoid numerical polarization inaccuracies. This symmetrization ensures that mesh-related artifacts affecting one circular polarization are mirrored into the opposite polarization and thus cancel out in calculations of effective index splitting or CD~\cite{Lee2018}. The maximum mesh element size is 34.2 nm.
We compute the effective refractive indices of the eigenmodes using the ARPACK eigenmode solver in the Mode Analysis study step centered around a refractive index of $n=2$. The simulations cover $r_{wg}$ or $t_{wg}$ from 50 to 200 nm with a 10 nm step and $n_{wg}$ from 1.5 to 4 with a 0.1 refractive index step. The resulting effective indices are then exported after a Global Evaluation of \texttt{ewfd.neff}.

\subsection*{3D full-wave solver including propagation}
We build three-dimensional waveguide sections with a transverse $xy$ cross section identical to the 2D mode-solver simulations, extended over a 2.5\,{\textmu}m length in the $z$ direction as illustrated in Figures \ref{fig:schema_profiles}c and \ref{fig:schema_profiles}d. The waveguide length is limited by computational constraints. The waveguide cylinder is embedded in a cylindrical domain that adds a 1\,{\textmu}m-thick vacuum layer around the waveguide, with scattering boundary conditions on the outer domain boundary. The resulting full cylindrical domain is meshed using tetrahedrons, with mirror symmetry imposed as in the 2D simulations.

We define two ports at both the input and output ends of the waveguide, each corresponding to one of the two orthogonal linear polarizations (electric fields along $x$ or $y$). These ports enable the measurement of transmittance for each polarization, and the creation of a circularly polarized mode in CD simulations. To evaluate OR, only one input port is used, as this creates the needed linear polarization. However, the OR rotates the linear polarization as the wave propagates, so two orthogonal output ports are needed to completely absorb the field at the output.

The injected circularly polarized mode is constructed by exciting two orthogonally polarized $\mathrm{HE}_{11}$ modes with a phase difference of $\pi/2$. In some cases, the polarizations of the $\mathrm{HE}_{11}$ modes generated by COMSOL are not perfectly orthogonal, leading to an elliptically polarized rather than purely circular mode. To correct for this issue, we divide the simulated CD by the degree of circular polarization (DOCP) of the injected mode. 
Additionally, rather than flipping the circular polarization of the injected mode to determine CD, we flip the sign of $\kappa$ for a given circular polarization. These two methods theoretically yield the same CD, but flipping the sign of $\kappa$ allows us to use the same injected mode to represent both polarizations for increased simulation repeatability.

The 3D simulations are carried out for $r_{wg}$ or $t_{wg}$ from 50 to 150 nm with a 10-nm step and $n_{wg}$ from 1.5 to 3 with a 0.1 refractive-index step.

\section*{Acknowledgments}
A.\ D.\ C.\ is financially supported by the Fund for Scientific Research F.\ R.\ S.\ -- FNRS through a FRIA grant. T.\ T.\ C.\ S., A.\ K.\ S., and  A.\ G.\ C.\ acknowledge the financial support of the European Research Council (ERC) under the European Union’s Horizon 2020 Research and Innovation Program (Grant Agreement 948804, CHANSON).


\bibliography{_references}

\end{document}